\documentclass[copyright,creativecommons]{eptcs}
\providecommand{\event}{ACL2 Workshop 2026}
\usepackage{underscore, latexsym,pifont,amsmath,amstext,amssymb,amsfonts,makeidx,url}
\title{A Formal Theory of Algebraic Field Extensions}
\author{David M.~Russinoff
\email{david@russinoff.com}
}
\def\titlerunning{A Formal Theory of Algebraic Field Extensions}
\def\authorrunning{D.M. Russinoff}

\begin{document}
\maketitle

\begin{abstract}
We present an ACL2 theory of fields and finite dimensional field extensions.  The primary challenge of this endeavor is the reification of certain metalogical concepts as logical objects.  First, the analysis of towers of field extensions requires the representation of a field, which is normally defined as a pair of operations on a set, as an object of the first-order logic of ACL2.  This is achieved for a class of fields that is general enough for our intended purposes, including algebraic number fields and finite fields.  The construction is based on a large clique of mutually recursive functions pertaining to the operations on a field and its polynomial ring.  Second, in anticipation of a planned formalization of Galois theory, which studies the automorphisms of a field extension as the elements of a group, we develop a scheme for representing field homomorphisms as ACL2 objects.  While Galois theory has previously been formalized with other provers, a distinguishing contribution of this work is the solution of the reification problem, allowing this to be done in a first-order, quantifier-limited logic, resulting in a largely executable implementation.

\end{abstract}

\section{Introduction}\label{intro}

It has been observed that ACL2 provides high levels of proof automation and computational power at the expense of logical expressiveness \cite{freek}.  Standard concepts of higher mathematics are generally difficult to define in a first order logic.  In particular, algebraic structures are naturally defined in terms of sets and operations, neither of which exist as objects of the ACL2 logic.  One means of addressing this deficiency is provided by constrained functions.  This feature of ACL2 is the basis of our formalization of matrices and vector spaces \cite{linear1, linear2,linear3}, which involves several {\tt encapsulate} forms.  The first defines a generic field through seven constrained functions:
{\tt (fp x)}, a predicate that recognizes an element of the field;
{\tt (f+ x y)} and {\tt (f* x y)}, the field operations of addition and multiplication;
{\tt (f0)} and {\tt (f1)}, the additive and multiplicative identities;
and {\tt (f- x)} and {\tt (f/ x)}; the additive and multiplicative inverse operators.
The exported constraints on these functions correspond to the usual field axioms.

A second encapsulation similarly defines the notion of a commutative ring with unity.  It is essentially the same as the first, but without the multiplicative inverse.  A third defines a generic finite dimensional vector space, also by means of seven constrained functions and associated axioms.  These include the usual functions associated with an abstract vector space: a predicate {\tt (vp x)} that recognizes vectors, vector addition {\tt (v+ x y)}, the constant zero vector {\tt (v0)}, the additive inverse {\tt (v- x)}, and scalar multiplication {\tt (v* c x)}.  The remaining two functions are nonstandard but critical to our formalization:

\begin{itemize}
\item {\tt (vbasis0)}: a canonical basis of the space;
\item {\tt (vcoords0 x)}: the coordinates of a vector {\tt x} with respect to the canonical basis.
\end{itemize}
Two additional encapsulations are required for our treatment of linear transformations: one provides a second vector space and the other specifies a generic linear transformation mapping the first space to the second.
These encapsulations effectively serve as the foundation of a theory of linear algebra.
Here we shall illustrate the application of this theory to finite dimensional field extensions.

On the other hand, this approach was found to be unsuitable for our formalization of finite group theory \cite{groups1, groups2, groups3}.  Since many of the proofs in this domain require induction on the order of a group, little can be accomplished with a single group.  While the algebraic structures represented by the encapsulations described above may be considered as {\it metalogical} objects, an effective formalization of group theory requires a representation of a group as a {\it logical} object, recognized by a defined ACL2 predicate {\tt groupp} that embodies the group axioms.

The reification of metalogical objects is a recurring theme of this paper.  The metalogical field given by the first encapsulation mentioned above is insufficient for our study of field theory, since we are interested in towers of field extensions.  Just as our formalization of group theory is limited to finite groups, we are unable to formulate a logical definition of an arbitrary field; instead, we define a predicate {\tt fieldp} that recognizes a class of fields that is sufficiently general for our intended purposes.  This class includes algebraic number fields (finite dimensional extensions of the rationals) and finite fields (finite dimensional extensions of prime fields).  To avoid confusion, we shall refer to the above encapsulation or any similar representation of a field by a set of functions as a {\it metafield}, reserving the term {\it field} for these defined ACL2 objects.  The definition of {\tt fieldp} is presented in Section~\ref{defs} as the culmination of a large clique of mutually recursive functions pertaining to the operations on fields and their polynomial rings.  In Section~\ref{props}, we describe a comprehensive inductive proof of the standard axioms for these operations.  Subsequent sections address the evaluation and factorization of polynomials and the application of linear algebra to establish the algebraic nature of finite field extensions.

This paper lays the groundwork for a formalization of Galois theory, the study of the automorphisms of a field extension as elements of a group.  This requires a representation of field homomorphisms as logical objects, which is the subject of Section~\ref{embeddings}.  These objects are shown to be exhaustively enumerable, with count bounded by the degree of the extension.

Galois theory has already been formalized in both Coq \cite{coq, gonthier} and Lean \cite{lean}, highly expressive type systems that naturally include the relevant structures as type classes.  A distinguishing contribution of our work is the solution of a difficult reification problem, allowing this to be done in a first-order, quantifier-limited, computational logic, resulting in executable definitions of the operations on fields and polynoimial rings as well as embeddings of field extensions and their composition, i.e., the operation of the Galois group.  However, our definition of polynomial irreducibility (Section~\ref{defs}) uses {\tt defchoose}; consequently, any function that depends on it, such as the predicate {\tt fieldp}, is not executable.

All results described in the paper are found in the ACL2 directory {\tt "books/projects/fields/"} (see the {\tt README} file in that directory).  Approximately 1500 lemmas were generated over the course of the effort, consuming roughly one month of the author's time.

\section{Definitions: Fields and Polynomials}\label{defs}

Our theory of fields rests on two fundamental notions: {\it base field} and {\it simple field extension}.  Since we are interested in number fields and finite fields, the fields of the rational numbers and of the integers modulo a prime are both base fields.  A simple extension of a field {\tt f} is constructed by the usual process of adjoining a root of an irreducible monic polynomial {\tt p} over {\tt f}.  The elements of such an extension are the polynomials over {\tt f} of degree less than that of {\tt p}; the field operations are polynomial addition and multiplication modulo {\tt p}.  A field will be recursively defined to be either a base field or a simple extension of a field.

Along with the rational and prime fields, we shall include the generic field described in Section~\ref{intro} as a base field, for two reasons: (1) this ensures that our results do not depend on any special properties shared by the rational and prime fields and may be applied to an extension of any other field of interest, and (2) the properties of the ring of polynomials over the generic field will be critical to a future installment of our theory of linear algebra pertaining to the characteristic polynomial of a matrix.  Thus, we begin with the following definition of an encoded base field:

\begin{small}
\begin{verbatim}
  (defund fbasep (f)
    (or (zerop f)       ;the rational field is encoded as 0
        (primep f)      ;the prime field of order p is encoded as p
        (equal f 'f0))) ;the generic field is encoded as the symbol f0
\end{verbatim}
\end{small}
As a matter of convenience, we shall informally refer to the rational field, the field of order {\tt p}, and the generic field as {\tt Q}, {\tt Fp}, and {\tt F0}, respectively. \footnote{We could instead have defined {\tt F0} to be the only base field, since our results could still be applied to all fields of interest by functional instantiation, but this definition eliminates the effort that is invariably entailed by that technique.}

The basic definitions of the following functions pertaining to base fields are straightforward:

\begin{itemize}
\item ({\tt beltp x f)}: the predicate that recognizes an element {\tt x} of a base field {\tt f};
\item {\tt (badd x y f)} and {\tt (bmul x y f)}: the operations on a base field;
\item {\tt (bzero f)} and {\tt (bone f)}: the additive and multiplicative identities;
\item {\tt (bneg x f)} and {\tt (brecip x f)}: the additive and multiplicative inverse operators.
\end{itemize}

In our formalization, a polynomial {\tt p} over a field {\tt f} is a proper list of elements of {\tt f} (its coefficients).  We define {\tt (degree p)} to be {\tt (len p) - 1}.  A simple extension of {\tt f} is a cons {\tt (p . f)}, where {\tt p} is an irreducible polynomial over {\tt f} (defined below).  Thus, a field is either a base field or a simple extension of its cdr.  This definition is the culmination of a large clique of mutually recursive functions pertaining to the field operations and the closely related operations of the polynomial ring over a field.  The final argument of each function of the clique is a field {\tt f}.  Admissibility depends on the observation that the clique is ordered so that whenever a function calls another that occurs later in the order, {\tt f} is replaced by {\tt (cdr f)}.

The functions of primary interest are those that characterize the structure of a field:

\begin{itemize}
\item {\tt (feltp x f)}: predicate that recognizes {\tt x} as an element of the field {\tt f};
\item {\tt (fadd x y f)} and {\tt (fmul x y f)}: field operations of addition and multiplication;
\item {\tt (fzero f)} and {\tt (fone f)}: additive and multiplicative identities;
\item {\tt (fneg x f)} and {\tt (frecip x f)}: additive and multiplicative inverses.
\end{itemize}
The definitions of the above functions depend on the corresponding functions pertaining to the ring of polynomials:

\begin{itemize}
\item {\tt (polyp p f)}: predicate that recognizes {\tt p} as a polynomial over {\tt f};
\item {\tt (padd p q f)} and {\tt (pmul p q f)}: ring operations of addition and multiplication;
\item {\tt (pzero f)} and {\tt (pone f)}: additive and multiplicative identities;
\item {\tt (pneg p f)}: additive inverse;
\item {\tt (pquot p q f)} and {\tt (prem p q f)}: quotient and remainder of polynomial division.
\end{itemize}
The additive identities are as follows; the multiplicative identities are similar:

\begin{small}
\begin{verbatim}
  (defund fzero (f)
    (if (consp f)
        (list (fzero (cdr f))) ;extension field
      (bzero f)))              ;base field
  (defund pzero (f) (list (fzero f)))
\end{verbatim}
\end{small}

As we have noted, a non-base field {\tt f} is a simple extension of {\tt (cdr f)}, and an element of {\tt f} is a polynomial over {\tt (cdr f)} of degree less than that of the polynomial {\tt (car f)}:

\begin{small}
\begin{verbatim}
  (defund feltp (x f)
    (if (consp f)
        (and (polyp x (cdr f))
             (< (degree x) (degree (car f))))
      (beltp x f)))
\end{verbatim}
\end{small}

The definition of {\tt (polyp p f)} is based on the predicate {\tt (feltsp l f)}, which recognizes an arbitrary proper list of field elements, called a {\it generalized polynomial}.  A polynomial is a non-nil generalized polynomial, either of degree 0 or with a nonzero leading coefficient:

\begin{small}
\begin{verbatim}
  (defund polyp (p f)
    (and (feltsp p f)
         (consp p)
         (or (null (cdr p))
             (not (equal (car p) (fzero f))))))
\end{verbatim}
\end{small}

The sum of two elements of an extension field is simply their polynomial sum.  The latter requires two auxiliary functions:

\begin{itemize}
\item {\tt (faddl x y f)} recursively computes the sum of two generalized polynomials;
\item {\tt (pstrip x f)} removes the leading zeroes of a generalized polynomial to produce a polynomial.
\end{itemize}

\begin{small}
\begin{verbatim}
  (defund fadd (x y f)
    (if (consp f)
        (padd x y (cdr f))
      (badd x y f)))
  (defund padd (p q f) (pstrip (faddl p q f) f))
\end{verbatim}
\end{small}

The additive inverses {\tt fneg} and {\tt pneg} are trivial.  The definitions of {\tt pmul}, {\tt pquot}, and {\tt prem} follow the usual procedures for polynomial multiplication and division.  The product of two elements of an extension field {\tt f} is derived from their polynomial product as the remainder upon division by {\tt (car f)}:

\begin{small}
\begin{verbatim}
  (defund fmul (x y f)
    (if (consp f)
        (prem (pmul x y (cdr f)) (car f) (cdr f))
      (bmul x y f)))
\end{verbatim}
\end{small}

The most obscure function in the clique is the multiplicative inverse, {\tt frecip}.  Its definition is based on the properties of polynomial divisibility, which is defined as follows:

\begin{small}
\begin{verbatim}
  (defund pdivides (q p f) (equal (prem p q f) (pzero f)))
\end{verbatim}
\end{small}
The greatest common divisor {\tt (pgcd p q f)} of polynomials {\tt p} and {\tt q} is the unique monic polynomial (i.e., with leading coefficient {\tt (fone f)}) of maximal degree that divides both {\tt p} and {\tt q}.  Its definition is essentially the Euclidean Algorithm (and is analogous to the {\tt gcd} of integers defined in {\tt "projects/num\-bers/euclid"}).  The algorithm also produces the {\it B\'{e}zout coefficients} {\tt (r\$ p q f)} and {\tt (s\$ p q f)}, which provide an expression for {\tt (pgcd p q f)} as a linear combination of {\tt p} and {\tt q}.
Further discussion of these functions is deferred to Section~\ref{props}, as is the motivation for the following definition:

\begin{small}
\begin{verbatim}
  (defund frecip (x f)
    (if (consp f)
        (prem (r$ x (car f) (cdr f)) (car f) (cdr f))
      (brecip x f)))
\end{verbatim}
\end{small}

Once the mutually recursive clique has been admitted, the notion of an extension field may be formally defined.  This requires a definition of polynomial reducibility.  While there exist algorithms for polynomial factorization over finite fields as well as algebraic number fields, we have not yet implemented such a procedure.  Our definition resorts to {\tt defchoose}, sacrificing the objective of full executability.  If a polynomial {\tt p} has a non-constant monic divisor of lesser degree, then the following function returns such a divisor and {\tt p} is said to be reducible:

\begin{small}
\begin{verbatim}
  (defchoose pfactor q (p f)
    (and (polyp q f) (monicp q f) (> (degree q) 0) (< (degree q) (degree p))
         (pdivides q p f)))
  (defund reduciblep (p f)
    (let ((q (pfactor p f)))
      (and (polyp q f) (monicp q f)
           (> (degree q) 0) (< (degree q) (degree p)) (pdivides q p f))))
  (defund irreduciblep (p f) (not (reduciblep p f)))
\end{verbatim}
\end{small}
The predicate {\tt fieldp} is defined recursively:

\begin{small}
\begin{verbatim}
  (defund fieldp (f)
    (if (consp f)
        (and (fieldp (cdr f))
             (polyp (car f) (cdr f)) (monicp (car f) (cdr f))
             (irreduciblep (car f) (cdr f)) (>= (degree (car f)) 2))
      (fbasep f)))
\end{verbatim}
\end{small}

\section{Properties of Fields and Polynomials}\label{props}

Our next objective is to prove that if {\tt f} satisfies the predicate {\tt fieldp}, then {\tt f} satisfies the field axioms, i.e., the properties corresponding to the constraints on the field {\tt F0}, and the polynomials over {\tt f} satisfy the axioms for a commutative ring with unity.  The proof will proceed by induction on the length of {\tt f}.  Thus, we shall show that {\tt f} satisfies the axioms if either (1) {\tt f} is a base field or (2) {\tt f} is an extension field and the axioms are satisfied by {\tt (cdr f)}.  Since the derivation of a given property in the latter case may invoke any number of properties of {\tt (cdr f)}, the proof cannot be decomposed into a separate proof for each axiom.  Apparently, the only practical solution involves a formulation based on {\tt defun-sk}.  Our proof consists of seven steps:\medskip

\noindent
{\bf Step 1}: In order to enable the induction, we begin by defining a predicate corresponding to each field axiom that holds iff the field {\tt f} satisfies the axiom.  These predicates require universal quantification, e.g.,

\begin{small}
\begin{verbatim}
  (defun-sk fadd-closed-p (f)
    (forall (x y)
      (implies (and (feltp x f) (feltp y f))
               (feltp (fadd x y f) f))))
\end{verbatim}
\end{small}
We define the predicate {\tt (field-axioms-p f)} to be the conjunction of these predicates.  For each of the field axioms, we prove a trivial lemma stating that the axiom follows from {\tt (field-axioms-p f)}, e.g., 

\begin{small}
\begin{verbatim}
  (defthm fadd-closed-*
    (implies (and (fieldp f) (field-axioms-p f) (feltp x f) (feltp y f))
             (feltp (fadd x y f) f))
\end{verbatim}
\end{small}
Along with these, we derive some simple consequences; together, these lemmas will form the basis of the proofs in Step 3.  The asterisk suffix is intended to reflect the hypothesis {\tt (field-axioms-p f)}, which will be removed in Step 7.\medskip

\noindent
{\bf Step 2}: We prove that the base fields satisfy the axioms:

\begin{small}
\begin{verbatim}
  (defthmd field-axioms-p-fbasep (implies (fbasep f) (field-axioms-p f)))
\end{verbatim}
\end{small}

\noindent
{\bf Step 3}: We derive the properties of the polynomial ring as consequences of the field axioms.  These include the ring axioms, e.g.,

\begin{small}
\begin{verbatim}
  (defthm padd-closed-*
    (implies (and (fieldp f) (field-axioms-p f) (polyp x f) (polyp y f))
             (polyp (padd x y f) f)))
\end{verbatim}
\end{small}
along with additional properties that are required for the proofs of Step 4.  Again, the hypothesis {\tt (field-axioms-p f)} will be removed in Step 7.\medskip

\noindent
{\bf Step 4}: As a consequence of the results of Step 3, we prove that each of the field axioms holds for an extension field, e.g.,

\begin{small}
\begin{verbatim}
(defthmd fadd-closed-**
  (implies (and (fieldp f) (consp f) (field-axioms-p (cdr f)) (feltp x f) (feltp y f))
           (feltp (fadd x y f) f)))
\end{verbatim}
\end{small}
The suffix is intended to reflect the dependence on the hypothesis {\tt (field-axioms-p (cdr f))}.\medskip

\noindent
{\bf Step 5}: For each field axiom, as a trivial consequence of the corresponding result of Step 4, we derive a lemma stating that the axiom follows from {\tt (field-axioms-p (cdr f))}.  We combine these lemmas to complete the inductive step of the proof:

\begin{small}
\begin{verbatim}
  (defthmd field-axioms-p-step
    (implies (and (fieldp f) (consp f) (field-axioms-p (cdr f)))
             (field-axioms-p f)))
\end{verbatim}
\end{small}

\noindent
{\bf Step 6}: We derive the following from the results of Steps 2 and 5 by induction:

\begin{small}
\begin{verbatim}
  (defthmd field-axioms-p-fieldp (implies (fieldp f) (field-axioms-p f)))
\end{verbatim}
\end{small}

\noindent
{\bf Step 7}: Applying the result of Step 6, we remove the {\tt field-axioms-p} hypothesis from the lemmas of Steps 1 and 3, producing the desired axiom statements along with the supporting lemmas proved in the process:

\begin{small}
\begin{verbatim}
  (defthm fadd-closed (implies (and (feltp x f) (feltp y f)) (feltp (fadd x y f) f))
\end{verbatim}
\end{small}

Steps 1, 5, 6, and 7 are straightforward.  The results of Step 2 are easily derived from the exported lemmas of the {\tt F0} encapsulation and the properties of the built-in operations of rational and integer arithmetic.  Most of the work lies in Step 3: in addition to the polynomial ring axioms, many results pertaining to polynomial division, divisibility, irreducibility, and the greatest common divisor are required for the proofs of Step 4.  As an example, consider the defining property of the multiplicative inverse:

\begin{small}
\begin{verbatim}
  (defthmd fmul-frecip-**
    (implies (and (fieldp f) (consp f) (field-axioms-p (cdr f))
                  (feltp x f) (not (equal x (fzero f))))
             (equal (fmul x (frecip x f) f) (fone f))))
\end{verbatim}
\end{small}
As noted in Section~\ref{defs}, we prove in Step 3 that under suitable conditions, the B\'{e}zout coefficients privide an expression for greatest common divisor of polynomials {\tt x} and {\tt y} as a linear combination of {\tt x} and {\tt y}:

\begin{small}
\begin{verbatim}
  g = (padd (pmul r x f) (pmul s y f) f)
\end{verbatim}
\end{small}
where {\tt g} = {\tt (pgcd x y f)}, {\tt r} = {\tt (r\$ x y f)} and {\tt s} = {\tt (s\$ x y f)}.  We shall instantiate this lemma with {\tt f'} = {\tt (cdr f)} substituted for {\tt f}.  Let {\tt x} be a nonzero element of {\tt f} and let {\tt y} = {\tt (car f)} be the irreducible polynomial that defines {\tt f} as a simple extension of {\tt f'}.  Then {\tt (degree x)} $<$ {\tt (degree y)}, which implies {\tt g} = {\tt (pone f')} = {\tt (fone f)}.  The above lemma {\tt fmul-frecip-**} now follows from the definitions of {\tt frecip}, {\tt fmul}, and {\tt fone} and the properties of {\tt prem} proved in Step 3.

\section{Embedding of a Field in an Extension Field}

A field {\tt e} is an extension of a field {\tt f} if either {\tt e} = {\tt f} or {\tt (cdr e)} is an extension of {\tt f}:

\begin{small}
\begin{verbatim}
  (defun extends (e f)
    (or (equal e f) (and (consp e) (extends (cdr e) f))))
  (defun extensionp (e f) (and (fieldp f) (fieldp e) (extends e f)))
\end{verbatim}
\end{small}
In this case, we have a natural embedding of {\tt f} in {\tt e} and an induced embedding of the corresponding polynomial rings:

\begin{small}
\begin{verbatim}
  (defund flift (x f e)
    (if (equal f e)
        x
      (and (consp e) (list (flift x f (cdr e))))))
  (defun plift (p f e)
    (if (consp p)
        (cons (flift (car p) f e) (plift (cdr p) f e))
      ()))
\end{verbatim}
\end{small}
It is easily shown that {\tt flift} is an injective mapping from the elements of {\tt f} to the elements of {\tt e} that preserves the field operations, and that the analogous properties hold for {\tt plift}.

One may naturally think of {\tt e} as a superset of {\tt f}.  This is clearly not the case in our formalization, since, for example, an element of {\tt Q} is not a polynomial over {\tt Q}.  Nor is it generally true of traditional constructions of field extensions, although many authors maintain the fiction of inclusion \cite{leinster, milne}.  Emil Artin, on the other hand, in his classic lecture notes on Galois theory \cite{artin}, addresses the issue by explicitly equating an element of {\tt f} with the corresponding constant polynomial over {\tt f}, so that {\tt f} is indeed a subset of {\tt e}.  This suggests a possible variation of our formalization that represents a polynomial as an improper list rather than a proper list, so that, for example, the rational polynomial $X^3 - 5X + 2$ is encoded as the list {\tt (1 0 -5 . 2)} rather than {\tt (1 0 -5 2)}, and the rational number 2 is also a rational polynomial.  Under this scheme, however, the problem of unambiguously defining the degree of a polynomial is nontrivial, if not insurmountable.  Suppose, for example, that {\tt f} is a simple extension of {\tt Q} generated by an irreducible polynomial of degree greater than 3.  Then {\tt (1 0 -5 . 2)} is an element of {\tt f}, and therefore a polynomial over {\tt f} of degree 0, but since 1, 0, -5, and 2 are also elements of {\tt f}, the same list is also a polynomial over {\tt f} of degree 3.  Artin does not address this problem.

Repeated attempts at an ideal solution have led to the conclusion that any modification of our polynomial encoding scheme that yields the desired inclusion relation, such as disambiguation by ``tagging'', would be prohibitively complicated.   We are resigned, therefore, to the embedding {\tt flift} defined above.  We shall find this to be a persistent but manageable inconvenience.

\section{Polynomial Evaluation and Factorization}

The definition of polynomial evaluation is straightforward:

\begin{small}
\begin{verbatim}
  (defun fpower (x n f) (if (zp n) (fone f) (fmul x (fpower x (1- n) f) f)))
  (defun peval (p x f)
    (if (consp p)
        (if (consp (cdr p))
            (fadd (fmul (car p) (fpower x (degree p) f) f)
                  (peval (pstrip (cdr p) f) x f)
                  f)
          (car p))
      ()))
\end{verbatim}
\end{small}
The {\it identity polynomial} over {\tt f} is a monic polynomial of degree 1, the value of which for each element of {\tt f} is the element itself.  We may think of this as the polynomial $X$:

\begin{small}
\begin{verbatim}
  (defund pid (f) (list (fone f) (fzero f)))
  (defthmd peval-pid
    (implies (and (fieldp f) (feltp x f)) (equal (peval (pid f) x f) x)))
\end{verbatim}
\end{small}
A {\it root} of a polynomial {\tt p} over {\tt f} is an element of {\tt f} for which the value of {\tt p} is {\tt (fzero f)}:

\begin{small}
\begin{verbatim}
  (defund prootp (x p f) (and (feltp x f) (equal (peval p x f) (fzero f))))
\end{verbatim}
\end{small}
We have described an extension field {\tt f} as the result of adjoining a root of the polynomial {\tt (car f)} to the field {\tt (cdr f)}.  To state this precisely, we define the {\it primitive element} of {\tt f} to be the identity polynomial of {\tt (cdr f)}:

\begin{small}
\begin{verbatim}
  (defund primitive (f) (pid (cdr f)))
\end{verbatim}
\end{small}
Since {\tt (primitive f)} is an element of {\tt f} and {\tt (car f)} is not a polynomial over {\tt f}, {\tt (primitive f)} cannot be a root of {\tt (car f)}; it is, however, a root of the lifting of {\tt (car f)} to {\tt f}:

\begin{small}
\begin{verbatim}
  (defthmd prootp-primitive
    (implies (and (fieldp f) (consp f))
             (prootp (primitive f) (plift (car f) (cdr f) f) f)))
\end{verbatim}
\end{small}

An element {\tt x} of {\tt f} is a root of a polynomial {\tt p} over {\tt f} iff {\tt p} is divisible by the monic linear polynomial {\tt (root-poly x f)} with constant term {\tt (fneg x f)}:

\begin{small}
\begin{verbatim}
  (defun root-poly (x f) (list (fone f) (fneg x f)))
  (defthmd prootp-pdivides
    (implies (and (fieldp f) (feltp x f) (polyp p f))
             (iff (prootp x p f)
                  (pdivides (root-poly x f) p f))))
\end{verbatim}
\end{small}
A list of the roots of a monic polynomial may be derived from its {\it factorization}:

\begin{small}
\begin{verbatim}
  (defun factorization (p f)
    (if (and (fieldp f) (polyp p f) (monicp p f) (>= (degree p) 2) (reduciblep p f))
        (let ((d (pfactor p f)))
          (append (factorization d f)
                  (factorization (pquot p d f) f)))
      (list p)))
\end{verbatim}
\end{small}
If {\tt p} is a monic polynomial over {\tt f}, then {\tt (factorization p f)} is a list of monic irreducible polynomials over {\tt f} with product {\tt p}.  An element {\tt x} is a root of {\tt p} iff {\tt (root-poly x f)} is a member of this list.  Thus, the list {\tt (proots p f)} of the distinct roots of {\tt p} is computed as follows:

\begin{small}
\begin{verbatim}
  (defun proots-aux (l f)
    (if (consp l)
        (let ((d (proots-aux (cdr l) f)) (r (fneg (cadar l) f)))
          (if (and (= (degree (car l)) 1) (not (member r d)))
              (cons r d)
            d))
      ()))
  (defund proots (p f) (proots-aux (factorization p f) f))
  
  (defthmd dlistp-proots (dlistp (proots p f)))
  (defthmd member-proots
    (implies (and (fieldp f) (polyp p f) (monicp p f) (>= (degree p) 1))
             (iff (member x (proots p f)) (prootp x p f))))
\end{verbatim}
\end{small}
The length of {\tt (factorization p f)} is bounded by the degree of {\tt p}, as is, therefore, the number of roots of {\tt p}:

\begin{small}
\begin{verbatim}
  (defthmd len-proots-bound
    (implies (and (fieldp f) (polyp p f) (monicp p f) (>= (degree p) 1))
             (<= (len (proots p f)) (degree p))))
\end{verbatim}
\end{small}

\section{Algebraic Nature of Finite Extensions}

The main result of this section is that if {\tt e} is an extension of {\tt f}, then for every element {\tt x} of {\tt e}, there is a polynomial {\tt p} over {\tt f} of which {\tt x} is a root, or more precisely, {\tt (prootp x (flift p f e) e)}.  In common parlance, {\tt e} is {\it algebraic} over {\tt f}.  The proof is based on the observation that {\tt e} is a vector space over {\tt f} and the functional instantiation of a key result of linear algebra found in {\tt "projects/linear/vectors"}.  Thus, we must identify analogs of the seven constrained vector space functions listed in Section~\ref{intro} and verify that they satisfy the associated axioms.  The first five of these are obvious:

\begin{itemize}
\item {\tt (feltp x e)}: the predicate that recognizes an element {\tt x} of the space;
\item {\tt (fadd x y e)}: vector addition;
\item {\tt (fzero e)}: the zero vector;
\item {\tt (fneg x e)}: the additive inverse operator;
\item {\tt (fmul (flift c f e) x e)}: scalar multiplication;
\end{itemize}
Each of the required properties of these functions either has been proved as a field axiom or is a trivial consequence thereof.  The canonical basis and the associated coordinate function remain to be defined.

In the case of a simple extension by a polynomial of degree {\it n}, the basis consists of the first {\it n} powers of the primitive element of {\tt e}:

\begin{small}
\begin{verbatim}
  (defun pid-powers (n f)
    (if (zp n)
        ()
      (cons (ppower (pid f) (1- n) f)
            (pid-powers (1- n) f))))
  (defund simple-extension-basis (e) (pid-powers (degree (car e)) (cdr e)))
\end{verbatim}
\end{small}
In the general case, the basis is computed recursively as the list of all products of members of \\ {\tt (simple-extension-basis e)} with members of the basis of {\tt (cdr e)}:

\begin{small}
\begin{verbatim}
  (defun ebasis0 (e f)
    (if (equal e f)
        (list (fone f))
      (and (consp e)
           (fmul-lists (simple-extension-basis e)
                       (plift (ebasis0 (cdr e) f) (cdr e) e)
                       e))))
\end{verbatim}
\end{small}
The dimension of the space, i.e., the length of the basis, is also computed recursively:

\begin{small}
\begin{verbatim}
  (defun edegree (e f)
    (if (equal e f)
        1
      (and (consp e)
          (* (degree (car e)) (edegree (cdr e) f)))))
  (defthm len-ebasis0
    (implies (extensionp e f) (= (edegree e f) (len (ebasis0 e f)))))
\end{verbatim}
\end{small}

The coordinate list of an element {\tt x} of {\tt e} with respect to {\tt (ebasis0 e f)} is computed in two steps:

\begin{itemize}
\item [(1)] Extend {\tt x} to a generalized polynomial of length {\tt (degree (car e))} by padding with zeroes;
\item [(2)] Compute the coordinate list of each member of this generalized polynomial with respect to \\
{\tt (ebasis0 (cdr e) f)} and append these lists.
\end{itemize}
This computation is performed by a pair of mutually recursive functions:

\begin{small}
\begin{verbatim}
   (mutual-recursion
    (defun ecoords0 (x e f)
      (if (equal e f)
          (list x)
        (and (consp e)
             (ecoords0-list (zpad x (degree (car e)) (cdr e))
                            (cdr e)
                            f))))
    (defun ecoords0-list (x e f)
      (if (consp x)
          (append (ecoords0 (car x) e f)
                  (ecoords0-list (cdr x) e f))
        ())))
\end{verbatim}
\end{small}
The required properties of these functions are expressed in terms of the following simple analogs of {\tt flistnp}, {\tt flistn0}, and {\tt fcomb}:
\begin{itemize}                          
\item {\tt (elistnp x n f)}: {\tt x} is a list of {\tt n} elements of {\tt e};
\item {\tt (elistn0 n f)}: the list of {\tt n} copies of {\tt (fzero e)};
\item {\tt (ecomb c l f)}: the linear combination determined by lists {\tt c} and {\tt l} of members of {\tt f} and {\tt e}, respectively.
\end{itemize}

\begin{small}
\begin{verbatim}
  (defthm ebasis0-lin-indep
    (implies (and (extensionp e f) (not (equal e f))
                  (elistnp c (edegree e f) f)
                  (equal (ecomb c (ebasis0 e f) e f) (fzero e)))
             (equal c (elistn0 (edegree e f) f))))
  (defthm ebasis0-spans
    (implies (and (extensionp e f) (not (equal e f))
                  (feltp x e))
             (equal x (ecomb (ecoords0 x e f) (ebasis0 e f) e f))))
\end{verbatim}
\end{small}

Next, we define a function {\tt edep-coeffs} with the following property: if $n$ = {\tt (edegree e f)} and{\tt l} is a list of elements of {\tt e} of length exceeding $n$, then {\tt (edep l e f)} provides a zero-sum linear combination of {\tt l}.  This is proved by functional instantiation of {\tt vcomb-v0-if->-vdim} (the corresponding theorem of {\tt "linear/vectors"}:

\begin{small}
\begin{verbatim}
  (defun ecoord-mat (l e f)
    (if (consp l)
        (cons (ecoords0 (car l) e f)
              (ecoord-mat (cdr l) e f))
      ()))
  (defun edep-coeffs (l e f)
    (nth (1- (len l)) (row-reduction-emat (ecoord-mat l e f) f)))
  (defthmd ecomb-fzero-if->-dim
    (implies (and (extensionp e f) (not (equal e f))
                  (posp m) (elistnp l m e) (> m (edegree e f)))
             (let ((c (edep-coeffs l e f)))
               (and (elistnp c m f)
                    (not (equal c (elistn0 m f)))
                    (equal (ecomb c l e f) (fzero e))))))
\end{verbatim}
\end{small}
We apply this result to the list of the first $n+1$ powers of an arbitrary element {\tt x} of {\tt e}.  This provides a polynomial over {\tt f} of degree at most $n$ of which {\tt x} is a root.  Dividing this polynomial by its leading coefficient ({\tt cmul} multiplies a polynomial by a constant), we may assume that it is monic:

\begin{small}
\begin{verbatim}
  (defund zero-poly (x e f)
    (if (equal e f)
        (root-poly x f)
      (let ((p (pstrip (edep-coeffs (fpowers x (1+ (edegree e f)) e) e f) f)))
        (cmul (frecip (car p) f) p f))))
\end{verbatim}
\end{small}
Finally, we search the factorization of this polynomial for an irreducible factor of which {\tt x} is a root.  This is the {\it minimal polynomial} of {\tt x}:

\begin{small}
\begin{verbatim}
  (defun min-poly-aux (x l e f)
    (if (consp l)
        (if (prootp x (plift (car l) f e) e)
            (car l)
          (min-poly-aux x (cdr l) e f))
      ()))
  (defund min-poly (x e f)
    (min-poly-aux x (factorization (zero-poly x e f) f) e f))
  (defthmd prootp-min-poly
    (implies (and (extensionp e f) (feltp x e))
             (let ((p (min-poly x e f)))
               (and (polyp p f) (monicp p f) (irreduciblep p f)
                    (>= (degree p) 1) (<= (degree p) (edegree e f))
                    (prootp x (plift p f e) e)))))
\end{verbatim}
\end{small}
Note that {\tt zero-poly} is defined constructively, but {\tt min-poly} is not.

\section{Embeddings of Extension Fields}\label{embeddings}

Let {\tt e} and {\tt k} be extensions of a field {\tt f}.  According to the standard mathematical definition, an {\it embedding} of {\tt e} in {\tt k} over {\tt f} is a mapping from {\tt e} to {\tt k} that preserves the field operations and {\it fixes} {\tt f}, i.e., for each element {\tt x} of {\tt f}, the image of {\tt (flift x f e)} is {\tt (flift x f k)}.  In the case {\tt e} = {\tt k}, these embeddings are the {\it automorphisms} of {\tt e} over {\tt f} and form the {\it Galois group} of the extension.

Our planned ACL2 formalization of Galois theory will require a logical representation of embeddings as ACL2 objects.  To avoid confusion, we shall refer to a function with the properties described above as a {\it meta-embedding}, reserving the term {\it embedding} for the corresponding ACL2 object.  Our definition of an embedding comprises three functions:

\begin{itemize}
\item {\tt (embed x phi k f)}: If {\tt x} is an element of {\tt e} and {\tt phi} is an embedding of {\tt e} in {\tt k} over {\tt f}, then this is the image of {\tt x} in {\tt k} under {\tt phi}.
\item {\tt (pembed p phi k f)}: If {\tt p} is a generalized polynomial over {\tt e}, then this is the image of {\tt p} under {\tt phi}, i.e, the generalized polynomial over {\tt k} constructed by replacing each coefficient of {\tt p} with its image under {\tt phi}.
\item {\tt (embeddingp phi e k f)}: This is the predicate that recognizes {\tt phi} as a well-formed embedding of {\tt e} in {\tt k} over {\tt f}.
\end{itemize}
The first two of these functions are mutually recursive:
\begin{small}
\begin{verbatim}
  (mutual-recursion
    (defund embed (x phi k f)
      (if (consp phi)
          (peval (pembed x (cdr phi) k f) (car phi) k)
        (flift x f k)))
    (defun pembed (p phi k f)
      (if (consp p)
          (cons (embed (car p) phi k f)
                (pembed (cdr p) phi k f))
        ())))
  (defund embeddingp (phi e k f)
    (if (equal e f)
        (null phi)
      (and (consp phi)
           (prootp (car phi) (pembed (car e) (cdr phi) k f) k)
           (embeddingp (cdr phi) (cdr e) k f))))
\end{verbatim}
\end{small}
Thus, an embedding {\tt phi} is a list of elements of {\tt k} of length {\tt (len e)} - {\tt (len f)}, constructed recursively as follows:

\begin{itemize}
\item If {\tt e} = {\tt f}, then {\tt phi} = {\tt ()} and {\tt (embed x phi k f)} = {\tt (flift x f k)}.
\item Otherwise,  {\tt (cdr phi)} is an embedding of {\tt (cdr e)} in {\tt k} over {\tt f} and {\tt (car phi)} is a root of the image of the polynomial {\tt (car e)} under {\tt (cdr phi)}.
\end{itemize}
In the latter case, {\tt (car phi)} is the image of {\tt (primitive e)} under {\tt phi}:

\begin{small}
\begin{verbatim}
  (defthmd embed-primitive
    (implies (and (extensionp e f) (extensionp k f) (not (equal e f))
                  (embeddingp phi e k f))
             (equal (embed (primitive e) phi k f)
                    (car phi))))
\end{verbatim}
\end{small}

It is easily shown that an embedding satisfies the properties of a meta-embedding.  One consequence of these properties is that an embedding is an injective map:

\begin{small}
\begin{verbatim}
(defthm embedding-1-1
  (implies (and (extensionp e f) (extensionp k f) (embeddingp phi e k f)
                (feltp x e) (feltp y e)
                (equal (embed x phi k f) (embed y phi k f)))
           (equal x y)))
\end{verbatim}
\end{small}
Conversely, we shall show that for any given meta-embedding, a corresponding embedding may be constructed.  Consider the generic meta-embedding {\tt phi0} constrained by the following encapsulation:

\begin{small}
\begin{verbatim}
  (encapsulate (((b0) => *) ((e0) => *) ((k0) => *) ((phi0 *) => *))
    (local (defun b0 () 0)) (local (defun e0 () 0)) (local (defun k0 () 0))
    (local (defun phi0 (x) x))
    (defthmd extensionp-e0-k0-b0 (and (extensionp (e0) (b0)) (extensionp (k0) (b0))))
    (defthm phi0-image (implies (feltp x (e0)) (feltp (phi0 x) (k0))))
    (defthm phi0-fzero-fone
      (and (equal (phi0 (fzero (e0))) (fzero (k0)))
           (equal (phi0 (fone (e0))) (fone (k0)))))
    (defthm phi0-fadd
      (implies (and (feltp x (e0)) (feltp y (e0)))
               (equal (phi0 (fadd x y (e0))) (fadd (phi0 x) (phi0 y) (k0)))))
    (defthm phi0-fmul
      (implies (and (feltp x (e0)) (feltp y (e0)))
               (equal (phi0 (fmul x y (e0))) (fmul (phi0 x) (phi0 y) (k0)))))
    (defthm phi0-fixes
      (implies (feltp x (b0)) (equal (phi0 (flift x (b0) (e0))) (flift x (b0) (k0))))))
\end{verbatim}
\end{small}
The corresponding embedding {\tt phi1} may be defined as follows:

\begin{small}
\begin{verbatim}
  (defun phi1-aux (d)
    (if (and (extensionp (e0) d) (extensionp d (b0)) (not (equal d (b0))))
        (cons (phi0 (flift (primitive d) d (e0)))
              (phi1-aux (cdr d)))
      ()))
  (defund phi1 () (phi1-aux (e0)))
\end{verbatim}
\end{small}
The claim of equivalence is affirmed by the following result:

\begin{small}
\begin{verbatim}
  (defthmd phi1-phi0
    (and (embeddingp (phi1) (e0) (k0) (b0))
         (implies (feltp x (e0)) (equal (embed x (phi1) (k0) (b0)) (phi0 x)))))
\end{verbatim}
\end{small}
This theorem is not merely of academic interest; by functional instantiation, it may be applied to define and establish the properties of various embeddings of interest.  As a simple illustration, we define the trivial embedding of {\tt e} in {\tt k} over {\tt f}, where {\tt k} is an extension of {\tt e} and {\tt e} is an extension of {\tt f}:

\begin{small}
\begin{verbatim}
  (defun trivial-embedding (e k f)
    (if (and (extends e f) (not (equal e f)))
        (cons (flift (primitive e) e k) (trivial-embedding (cdr e) k f))
      ()))
\end{verbatim}
\end{small}
We also define the following function, which emulates the definition of {\tt phi1-aux}:

\begin{small}
\begin{verbatim}
  (defun trivial-embedding-aux (e d k f)
    (if (and (extensionp e d) (extensionp d f) (not (equal d f)))
        (cons (flift (primitive d) d k)
              (trivial-embedding-aux e (cdr d) k f))
      ()))
\end{verbatim}
\end{small}
These two functions are easily shown to be related as follows:

\begin{small}
\begin{verbatim}
  (defthmd trivial-embedding-aux-rewrite
    (implies (and (extensionp e d) (extensionp d f))
             (equal (trivial-embedding-aux e d k f)
                    (trivial-embedding d k f))))
\end{verbatim}
\end{small}
We functionally instantiate {\tt phi1-phi0}, substituting {\tt (trivial-embedding-aux e d k f)} for \\
{\tt (phi1-aux d)}, {\tt (trivial-embedding e k f)} for {\tt (phi1)}, and {\tt (flift x e k)} for {\tt (phi0 x)}.  Since {\tt (flift x e k)} is a meta-embedding, i.e., it satisfies the constraints on {\tt phi0}, this yields

\begin{small}
\begin{verbatim}
  (defthmd trivial-embedding-flift
    (implies (and (extensionp k e) (extensionp e f))
             (and (embeddingp (trivial-embedding e k f) e k f)
                  (implies (feltp x e)
                           (equal (embed x (trivial-embedding e k f) k f)
                                  (flift x e k))))))
\end{verbatim}
\end{small}
The case {\tt e} = {\tt k} is the identity embedding of {\tt e} in {\tt e} over {\tt f}:

\begin{small}
\begin{verbatim}
  (defund id-embedding (e f) (trivial-embedding e e f))
  (defthmd id-embedding-id
    (implies (extensionp e f)
             (and (embeddingp (id-embedding e f) e e f)
                  (implies (feltp x e) (equal (embed x (id-embedding e f) e f) x)))))
\end{verbatim}
\end{small}

Now let {\tt e}, {\tt k}, and {\tt g} be extensions of {\tt f}.  If {\tt phi} embeds {\tt e} in {\tt g} and {\tt psi} embeds {\tt g} in {\tt k}, then their composition embeds {\tt e} in {\tt k}.  This is defined as follows:

\begin{small}
\begin{verbatim}
  (defun comp-embedding (psi phi e k f)
    (if (and (extends e f) (not (equal e f)))
        (cons (embed (car phi) psi k f) (comp-embedding psi (cdr phi) (cdr e) k f))
      ()))
\end{verbatim}
\end{small}
The same functional instantiation scheme as outlined for the preceding example yields

\begin{small}
\begin{verbatim}
  (defthmd embeddingp-comp-embedding
    (implies (and (extensionp e f) (extensionp g f) (extensionp k f)
                  (embeddingp phi e g f) (embeddingp psi g k f))
             (and (embeddingp (comp-embedding psi phi e k f) e k f)
                  (implies (feltp x e)
                           (equal (embed x (comp-embedding psi phi e k f) k f)
                                  (embed (embed x phi g f) psi k f)))))) 
\end{verbatim}
\end{small}

We follow this scheme once again to define the inverse of an embedding, which exists when the two extensions are of the same degree.  We first establish two important properties of embeddings as consequences of our results on vector spaces ({\tt "projects/linear/vectors"}).  Clearly, an embedding of {\tt e} in {\tt k} over {\tt f} satisfies the properties of an injective linear transformation from {\tt e} to {\tt k} as vector spaces over {\tt f}.  By functional instantiation of the lemma {\tt injection-dim-<=}, the dimension of {\tt e} is bounded by that of {\tt k}:

\begin{small}
\begin{verbatim}
  (defthmd embedding-degree-<=
    (implies (and (extensionp e f) (extensionp k f) (embeddingp phi e k f))
             (<= (edegree e f) (edegree k f))))
\end{verbatim}
\end{small}
It similarly follows from the lemma {\tt injection-surjection-dim-=} that this linear transformation is surjective iff the dimensions are equal:

\begin{small}
\begin{verbatim}
  (defchoose preembed x (y phi e k f) (and (feltp x e) (equal (embed x phi k f) y)))
  (defun-sk surjective-embedding-p (phi e k f)
    (forall (y)
      (implies (feltp y k)
               (let ((x (preembed y phi e k f)))
                 (and (feltp x e) (equal (embed x phi k f) y))))))
  (defthm embedding-surjective
    (implies (and (extensionp e f) (extensionp k f) (embeddingp phi e k f))
             (iff (equal (edegree e f) (edegree k f))                
                  (surjective-embedding-p phi e k f))))
\end{verbatim}
\end{small}
In this case, we shall say that {\tt phi} is an {\it isomorphism} from {\tt e} to {\tt k} over {\tt f}.  By functional instantiation of {\tt lin-lin-inv}, we have a constructive version of {\tt preembed} in the case of an isomorphism:

\begin{small}
\begin{verbatim}
  (defun embedding-mat (phi e k f) (ecoord-mat (pembed (ebasis0 e f) phi k f) k f))
  (defun embedding-inv (y phi e k f)
    (ecomb (car (emat* (list (ecoords0 y k f))
                       (inverse-emat (embedding-mat phi e k f) f)
                       f))
           (ebasis0 e f) e f))
  (defthm embed-embedding-inv
    (implies (and (extensionp e f) (extensionp k f) (iso-embeddingp phi e k f)
                  (feltp y k))
           (let ((x (embedding-inv y phi e k f)))
             (and (feltp x e) (equal (embed x phi k f) y)))))
\end{verbatim}
\end{small}
The definition of the inverse isomorphism emulates the definition of {\tt phi1}:
          
\begin{small}
\begin{verbatim}
  (defun inv-embedding-aux (phi e k d f)
    (and (extends k d) (extends d f) (not (equal d f))
         (cons (embedding-inv (flift (primitive d) d k) phi e k f)
               (inv-embedding-aux phi e k (cdr d) f))))
  (defun inv-embedding (phi e k f) (inv-embedding-aux phi e k k f))
\end{verbatim}
\end{small}
Again, the critical properties of this function are proved by functional instantiation of {\tt phi1-phi0}, e.g.,

\begin{small}
\begin{verbatim}
  (defthmd embed-inv-embedding
    (implies (and (extensionp e f) (extensionp k f) (iso-embeddingp phi e k f)
                  (feltp x k))
             (equal (embed (embed x (inv-embedding phi e k f) e f) phi k f)
                    x)))
\end{verbatim}
\end{small}

A list {\tt (embeddings e k f)} of all embeddings of {\tt e} in {\tt k}  over {\tt f} may be constructed recursively: for each member of the list {\tt (embeddings (cdr e) k f)}, we construct the list of extensions to {\tt e} by prepending each of the roots of {\tt (pembed (car e) phi k f)}.  These lists are appended together to form {\tt (embeddings e k f)}.  It is easily proved by induction that this list is exhaustive:

\begin{small}
\begin{verbatim}
  (defthmd all-embeddings
    (implies (and (extensionp e f) (extensionp k f))
             (iff (member phi (embeddings e k f))
                  (embeddingp phi e k f))))
\end{verbatim}
\end{small}
Since the number of extensions of a member of {\tt (embeddings (cdr e) k f)} is bounded by the degree of {\tt (car e)}, the total number of embeddings is bounded by the degree of the extension:

\begin{small}
\begin{verbatim}
  (defthmd len-embeddings
    (implies (and (extensionp e f) (extensionp k f))
             (<= (len (embeddings e k f)) (edegree e f))))
\end{verbatim}
\end{small}
In a sequel to this paper, we shall define the properties of a Galois extension, for which this bound becomes equality.

\section{Future Directions: Formal Galois Theory}\label{future}

This paper is a major step toward an ACL2 formalization of Galois theory, which is well underway.  The results of the preceding section pertaining to field embeddings and their composition and inverses lead to a straightforward construction of the Galois group of automorphisms of a field extension.  For finite fields and number fields, the fields operations as well as the Galois group operation and inverse operator are executable.  The same is true for an extension of any base field with executable operations.  An executable definition of polynomial factorization remains to be implemented.

We also acknowledge a deficiency of our formalization that precludes a comprehensive formal statement of the Fundamental Theorem of Galois Theory, which refers to a one-one correspondence between the subgroups of the Galois group of an extension and the intermediate fields of the extension.  If {\tt e} is an extension of {\tt k} and {\tt k} is an extension of {\tt f}, the {\it Galois subgroup} of {\tt k} is the group of automorphisms of {\tt e} over {\tt f} that fix the elements of {\tt k}.  We prove (under the hypotheses of the theorem) that {\tt k} is precisely the fixed field of this subgroup.  However, given an arbitrary subgroup {\tt h} of the automorphism group of {\tt e} over {\tt f}, while the fixed field of {\tt h} is a metafield included in {\tt e}, it is not in general one of the fields that occur in the construction of {\tt e} as an extension of {\tt f}.

In this situation, however, we can construct parallel extensions {\tt k'} of {\tt f} and {\tt e'} of {\tt k'} and an isomorphism from {\tt e} to {\tt e'} over {\tt f} such that {\tt h} corresponds to the Galois subgroup of {\tt k'} under this isomorphism.  This results in a variant of the usual statement of the Fundamental Theorem.  This deviation is not expected to cause any difficulties with respect to any intended applications.   One of these is the application of finite fields to error-correcting codes, an area of practical significance to a project in progress at Arm, Inc.  Another is the development of the theory of quadratic number fields as a prelude to a formal proof of the unsolvability of Hilbert's tenth problem.

\nocite{*}
\bibstyle{eptcs}
\bibliographystyle{eptcs}
\bibliography{fields}

\begin{thebibliography}{10}
\providecommand{\bibitemdeclare}[2]{}
\providecommand{\surnamestart}{}
\providecommand{\surnameend}{}
\providecommand{\urlprefix}{Available at }
\providecommand{\url}[1]{\texttt{#1}}
\providecommand{\href}[2]{\texttt{#2}}
\providecommand{\urlalt}[2]{\href{#1}{#2}}
\providecommand{\doi}[1]{doi:\urlalt{http://dx.doi.org/#1}{#1}}
\providecommand{\eprint}[1]{arXiv:\urlalt{https://arxiv.org/abs/#1}{#1}}
\providecommand{\bibinfo}[2]{#2}

\bibitemdeclare{book}{artin}
\bibitem{artin}
\bibinfo{author}{Emil \surnamestart Artin\surnameend} (\bibinfo{year}{1959}):
  \emph{\bibinfo{title}{Galois Theory}}, \bibinfo{edition}{2nd} edition.
\newblock {\sl \bibinfo{series}{Notre Dame Mathematical
  Lectures}}~\bibinfo{volume}{2}, \bibinfo{publisher}{University of Notre
  Dame}.

\bibitemdeclare{book}{coq}
\bibitem{coq}
\bibinfo{author}{Yves \surnamestart Bertot\surnameend}, \bibinfo{author}{George
  \surnamestart Gonthier\surnameend}, \bibinfo{author}{Assia \surnamestart
  Mahboubi\surnameend} \& \bibinfo{author}{Enrico \surnamestart
  Tassi\surnameend} (\bibinfo{year}{2022}): \emph{\bibinfo{title}{Mathematical
  Components}}.
\newblock \bibinfo{publisher}{Zenodo}, \doi{10.5281/zenodo.3999478}.
\newblock \urlprefix\url{https://math-comp.github.io/mcb/}.

\bibitemdeclare{inproceedings}{lean}
\bibitem{lean}
\bibinfo{author}{Thomas \surnamestart Browning\surnameend} \&
  \bibinfo{author}{Patrick \surnamestart Lutz\surnameend}
  (\bibinfo{year}{2021}): \emph{\bibinfo{title}{Formalizing Galois Theory}}.
\newblock In: {\sl \bibinfo{booktitle}{Logic in Computer Science (cs.LO)}},
  \doi{10.48550/arXiv.2107.10988}.
\newblock \urlprefix\url{https://arxiv.org/abs/2107.10988}.

\bibitemdeclare{inproceedings}{gonthier}
\bibitem{gonthier}
\bibinfo{author}{Georges \surnamestart Gonthier\surnameend},
  \bibinfo{author}{Andrea \surnamestart Asperti\surnameend},
  \bibinfo{author}{Jeremy \surnamestart Avigad\surnameend},
  \bibinfo{author}{Yves \surnamestart Bertot\surnameend},
  \bibinfo{author}{Cyril \surnamestart Cohen\surnameend},
  \bibinfo{author}{Fran\c{c}ois \surnamestart Garillot\surnameend},
  \bibinfo{author}{St\'{e}phane~Le \surnamestart Roux\surnameend},
  \bibinfo{author}{Assia \surnamestart Mahboubi\surnameend},
  \bibinfo{author}{Russell \surnamestart O’Connor\surnameend},
  \bibinfo{author}{Sidi~Ould \surnamestart Biha\surnameend},
  \bibinfo{author}{Ioana \surnamestart Pasca\surnameend},
  \bibinfo{author}{Laurence \surnamestart Rideau\surnameend},
  \bibinfo{author}{Alexey \surnamestart Solovyev\surnameend},
  \bibinfo{author}{Enrico \surnamestart Tassi\surnameend} \&
  \bibinfo{author}{Laurent \surnamestart Th\'{e}ry\surnameend}
  (\bibinfo{year}{2013}): \emph{\bibinfo{title}{A Machine-Checked Proof of the
  Odd Order Theorem}}.
\newblock In: {\sl \bibinfo{booktitle}{International Conference on Interactive
  Theorem Proving}}, pp. \bibinfo{pages}{163--179},
  \doi{10.1007/978-3-642-39634-2_14}.

\bibitemdeclare{book}{leinster}
\bibitem{leinster}
\bibinfo{author}{Tom \surnamestart Leinster\surnameend} (\bibinfo{year}{2024}):
  \emph{\bibinfo{title}{Galois Theory}}.
\newblock \bibinfo{publisher}{University of Edinburgh},
  \doi{10.48550/arXiv.2408.07499}.
\newblock \urlprefix\url{https://arxiv.org/abs/2408.07499}.

\bibitemdeclare{inproceedings}{lenstra}
\bibitem{lenstra}
\bibinfo{author}{A.~K. \surnamestart Lenstra\surnameend}
  (\bibinfo{year}{1982}): \emph{\bibinfo{title}{Lattices and Factorization of
  Polynomials over Algebraic Number Fields}}.
\newblock In \bibinfo{editor}{Jacques \surnamestart Calmet\surnameend}, editor:
  {\sl \bibinfo{booktitle}{Computer Algebra}}, \bibinfo{publisher}{Springer},
  \bibinfo{address}{Berlin, Heidelberg}, pp. \bibinfo{pages}{32--39},
  \doi{10.1007/3-540-11607-9_4}.

\bibitemdeclare{book}{milne}
\bibitem{milne}
\bibinfo{author}{James~S. \surnamestart Milne\surnameend}
  (\bibinfo{year}{2022}): \emph{\bibinfo{title}{Fields and Galois Theory}}.
\newblock \bibinfo{publisher}{Kea Books}.
\newblock \urlprefix\url{www.jmilne.org/math/}.

\bibitemdeclare{inproceedings}{groups1}
\bibitem{groups1}
\bibinfo{author}{David~M. \surnamestart Russinoff\surnameend}
  (\bibinfo{year}{2022}): \emph{\bibinfo{title}{A Formalization of Finite Group
  Theory}}.
\newblock In: {\sl \bibinfo{booktitle}{ACL2 2022: 17th International Workshop
  on the ACL2 Theorem Prover and its Applications}}, \bibinfo{address}{Austin,
  Texas}, \doi{10.4204/EPTCS.359.10}.

\bibitemdeclare{inproceedings}{groups2}
\bibitem{groups2}
\bibinfo{author}{David~M. \surnamestart Russinoff\surnameend}
  (\bibinfo{year}{2023}): \emph{\bibinfo{title}{A Formalization of Finite Group
  Theory: Part II}}.
\newblock In: {\sl \bibinfo{booktitle}{ACL2 2023: 18th International Workshop
  on the ACL2 Theorem Prover and its Applications}}, \bibinfo{address}{Austin,
  Texas}, \doi{10.4204/EPTCS.393.4}.

\bibitemdeclare{inproceedings}{groups3}
\bibitem{groups3}
\bibinfo{author}{David~M. \surnamestart Russinoff\surnameend}
  (\bibinfo{year}{2023}): \emph{\bibinfo{title}{A Formalization of Finite Group
  Theory: Part III}}.
\newblock In: {\sl \bibinfo{booktitle}{ACL2 2023: 18th International Workshop
  on the ACL2 Theorem Prover and its Applications}}, \bibinfo{address}{Austin,
  Texas}, \doi{10.4204/EPTCS.393.5}.

\bibitemdeclare{inproceedings}{linear1}
\bibitem{linear1}
\bibinfo{author}{David~M. \surnamestart Russinoff\surnameend}
  (\bibinfo{year}{2025}): \emph{\bibinfo{title}{A Formalization of Elementary
  Linear Algebra: Part I}}.
\newblock In: {\sl \bibinfo{booktitle}{ACL2 2025: 19th International Workshop
  on the ACL2 Theorem Prover and its Applications}}, \bibinfo{address}{Austin,
  Texas}, \doi{10.4204/EPTCS.423.1}.

\bibitemdeclare{inproceedings}{linear2}
\bibitem{linear2}
\bibinfo{author}{David~M. \surnamestart Russinoff\surnameend}
  (\bibinfo{year}{2025}): \emph{\bibinfo{title}{A Formalization of Elementary
  Linear Algebra: Part II}}.
\newblock In: {\sl \bibinfo{booktitle}{ACL2 2025: 19th International Workshop
  on the ACL2 Theorem Prover and its Applications}}, \bibinfo{address}{Austin,
  Texas}, \doi{10.4204/EPTCS.423.2}.

\bibitemdeclare{inproceedings}{linear3}
\bibitem{linear3}
\bibinfo{author}{David~M. \surnamestart Russinoff\surnameend}
  (\bibinfo{year}{2026}): \emph{\bibinfo{title}{A Formalization of Elementary
  Linear Algebra: Part III}}.
\newblock In: {\sl \bibinfo{booktitle}{ACL2 2026: 20th International Workshop
  on the ACL2 Theorem Prover and its Applications}}, \bibinfo{address}{Menlo
  Park, California}.

\bibitemdeclare{book}{freek}
\bibitem{freek}
\bibinfo{editor}{Freek \surnamestart Wiedijk\surnameend}, editor
  (\bibinfo{year}{2006}): \emph{\bibinfo{title}{The Seventeen Provers of the
  World}}.
\newblock {\sl \bibinfo{series}{Lecture Notes in Computer Science}}
  \bibinfo{volume}{3600}, \bibinfo{publisher}{Springer},
  \doi{10.1007/11542384}.

\end{thebibliography}
\end{document}